\documentclass[11pt, letterpaper]{article}
\RequirePackage{ifxetex,ifluatex}
\ifnum 0\ifxetex 1\fi\ifluatex 1\fi=0 
\usepackage[T1]{fontenc}
\usepackage[utf8]{inputenc}
\usepackage{lmodern}
\else 
\usepackage{fontspec}
\defaultfontfeatures{Ligatures=TeX,Scale=MatchLowercase}
\fi

\usepackage{microtype}
\usepackage{authblk}

\usepackage[english]{babel}
\usepackage[autostyle=true]{csquotes}
\MakeOuterQuote{"}

\usepackage{graphicx} 
\graphicspath{ {./figures/} }

\newif\ifarxiv
\arxivtrue
\ifarxiv\else
\usepackage[figuresonly,nolists,nomarkers]{endfloat}
\fi
\newcommand{\supplementary}[1]{\ifarxiv\Cref{#1}\else the supplementary materials\fi}

\usepackage{tabularx}
\usepackage{booktabs}
\usepackage{makecell}

\usepackage{amsmath}

\usepackage[margin=1in]{geometry}

\usepackage[backend=biber,
  autocite=superscript,
  sorting=none,
  doi=true,
url=true]{biblatex}
\AtEveryBibitem{%
  \clearfield{urlyear}\clearfield{urlmonth}\clearfield{urlday}%
  \iffieldundef{doi}{}{\clearfield{url}}%
}

\usepackage[
  colorlinks=true,
  linkcolor=black,
  citecolor=black,
  urlcolor=black
]{hyperref}

\usepackage[nameinlink]{cleveref}
\crefname{figure}{Fig.}{Figs.}
\Crefname{figure}{Fig.}{Figs.}
\crefname{equation}{Eq.}{Eqs.}
\Crefname{equation}{Eq.}{Eqs.}

\title{An AI-Based Simulator for Radiotherapy Plan Review Training: Development and International Validation Study}
\author[1, 2]{Skylar S. Gay, PhD}
\author[2]{Tucker J. Netherton, DMP, PhD}
\author[3]{Angela Giselvania, MD, PhD}
\author[3]{J. Garin D. L. Linggo, MD}
\author[4]{Kartika Erida Brohet, Sp.Onk Rad, Sub.Spes AP (K.)}
\author[5, 6]{Jeannete Parkes, MD}
\author[7, 8]{Henriette Burger, MD}
\author[7, 8]{Christoph Trauernicht, PhD}
\author[5, 6]{Nanette Joubert, M.Med.Sc Medical Physics}
\author[2]{Zhiqian H. Yu, PhD}
\author[9]{Anuja Jhingran, MD}
\author[10]{Beth M. Beadle, MD, PhD}
\author[11]{Brent Parker, PhD, MBA}
\author[9]{Chelsea Pinnix, MD, PhD}
\author[12]{Sanjay Shete, PhD}
\author[13]{Carlos E. Cardenas, PhD}
\author[ ]{Planning Quality Consortium\ifarxiv\thanks{Consortium members are listed in the \hyperref[sec:consortium]{Planning Quality Consortium} section.}\fi}
\author[2]{Laurence E. Court, PhD}

\affil[1]{The University of Texas MD Anderson Cancer Center UTHealth Houston Graduate School of Biomedical Science}
\affil[2]{Department of Radiation Physics, The University of Texas MD Anderson Cancer Center}
\affil[3]{Cipto Mangunkusumo Hospital - Faculty of Medicine, Universitas Indonesia}
\affil[4]{Dharmais National Cancer Center Indonesia}
\affil[5]{University of Cape Town}
\affil[6]{Groote Schuur Hospital}
\affil[7]{Stellenbosch University}
\affil[8]{Tygerberg Hospital}
\affil[9]{Department of Radiation Oncology, The University of Texas MD Anderson Cancer Center}
\affil[10]{Stanford University}
\affil[11]{The University of Texas Medical Branch}
\affil[12]{Department of Biostatistics, The University of Texas MD Anderson Cancer Center}
\affil[13]{Department of Radiation Oncology, The University of Alabama at Birmingham}

\date{}

\begin{document}

\maketitle

\ifarxiv\else\newpage\fi
\begin{abstract}
  \textbf{Purpose:} Rising global demand for radiotherapy requires substantially more trained clinicians. However, traditional clinic-based education is difficult to scale because it relies on one-to-one supervision and coordinating busy clinical schedules, and may offer limited case diversity and delayed feedback. To address these challenges, we developed and evaluated a web-based, artificial intelligence (AI)-driven simulator for interactive, deliberate practice in radiotherapy plan-quality review.

  \textbf{Methods and Materials:} In a two-phase educational study, the platform dynamically simulated suboptimal head and neck (HN) and gynecological (GYN) radiotherapy plans, which users reviewed and iteratively improved using natural-language directives. Phase 1 evaluated 16 local clinical physicists and radiation therapists over one week. Phase 2 enrolled 61 international radiation oncology residents over one month. The primary educational outcome was paired change in plan-review assessment scores from baseline to follow-up. Secondary outcomes included self-reported confidence and usability.

  \textbf{Results:} Among users who completed training, local participants' mean scores increased by 17.5 percentage points for GYN and 6.3 for HN plans; the ten international participants who completed the required training improved by 9.5 points for GYN and 13.3 for HN. Confidence in recognizing and addressing deficiencies increased across all survey items. Network performance and competing clinical responsibilities limited longitudinal international participation, contributing to attrition.

  \textbf{Conclusions:} An interactive, AI-driven simulator can provide accessible, low-stakes, feedback-rich deliberate practice in radiotherapy plan review, improving learner assessment performance and confidence across multidisciplinary and international cohorts.
\end{abstract}

\ifarxiv\else\newpage\fi
\section{Introduction}

Globally, over 10 million patients require radiotherapy annually, with demand projected to continue rising in the coming decades~\autocite{zhuGlobalRadiotherapyDemands2024}. Meeting this need will require a large and sustained workforce increase~\autocite{wardEstimatingImpactScaling2026, zhuGlobalRadiotherapyDemands2024}. The specialized training required, often spanning a decade or more, will represent increased strain on education programs.

Radiotherapy education depends heavily on apprenticeship-style learning in the clinic for many core tasks such as radiotherapy plan review~\autocite{boydResidentTeachingFaculty2025, schubertCurrentStatePhysics2020, wallsLearningRadiotherapyState2020}. Although clinically authentic, this approach is difficult to scale as it relies on one-to-one supervision, difficulties aligning trainee and attending schedules, and learning opportunities that may be subject to limited case diversity and delayed feedback~\autocite{boydResidentTeachingFaculty2025, rassieApprenticeshipModelClinical2017, wallsLearningRadiotherapyState2020}. Furthermore, learning is done in high-stakes environments where mistakes can impact patient safety. Consequently, residents report limited confidence, competency, and educational preparation for plan review~\autocite{boydResidentTeachingFaculty2025, wuTargetedNeedsAssessment2020}. Although confidence increases during residency, knowledge gaps persist even among senior trainees~\autocite{boydResidentTeachingFaculty2025, wuTargetedNeedsAssessment2020}. Similar limitations are reported globally~\autocite{casswellUKTrainingClinical2018, celikHealthCareReforms2014, francoSTYRO2011Project2013, likhachevaRedBeamPresent2017, lopezguerraNewPerspectivesRadiation2012, wallsLearningRadiotherapyState2020} and are likely to amplify with the increased workforce training demands.

Simulation-based education can help address these limitations in effectively scaling education by providing exposure to diverse cases, rapid feedback, and low-stakes learning environments. However, radiotherapy plan-review simulation is relatively underused in education~\autocite{schubertCurrentStatePhysics2020} and typically relies on static examples, which are labor-intensive to create and susceptible to memorization. Modern artificial intelligence (AI), including dose-modification or language models, creates an opportunity for interactive simulation in which trainees can review realistic plans, request changes, and rapidly observe the dosimetric consequences.

Therefore, we developed and evaluated an AI-driven simulator for radiotherapy plan review education. The web-based interface presents dynamically-generated suboptimal head and neck (HN) and gynecological (GYN) treatment plans and allows users to practice improving plan quality through natural-language directives, as if communicating with a planner. We evaluated the platform in local multidisciplinary and international training cohorts from three continents and six institutions.

\section{Methods and Materials}
\subsection{Study Design and Validation Framework}
We conducted a two-phase study to evaluate a web-based, AI-driven simulator for radiotherapy plan review education using a four-part validation framework: technical deployment, clinician-rated realism, educational effectiveness, and end-user acceptability. These domains assessed remote AI-supported plan review; clinical plausibility of generated plans; paired assessment-score changes; and user confidence, usability, and perceived educational value. The study was approved by the University of Texas MD Anderson Cancer Center Quality Improvement Advisory Board (project registration ID: 1460).

\subsection{Participants and Study Procedures}
Across both phases, 77 participants were enrolled and 26 were included in the final evaluation. In phase 1, 16 local clinical physicists and radiation therapists from a comprehensive cancer center completed baseline assessment, simulator use, and follow-up assessment (``cohort one''). Participants were assigned to either the HN or GYN training module, with assignment preferentially opposite to their primary clinical experience to reduce prior knowledge influence. Participants used the simulator independently for approximately 1 week before completing the follow-up assessment.

In phase 2, 61 radiation oncology residents or registrars from the USA, Indonesia, and South Africa were enrolled and given access to both disease-site modules for approximately 1 month. Because many participants did not complete sufficient simulator use, the phase 2 educational-effectiveness analysis included only the 10 participants who completed the required 4-week training period and a follow-up assessment or qualifying quiz (``cohort two'').

\subsection{Simulator Intervention}
The simulator was designed to provide repeated, low-stakes practice in radiotherapy plan-quality assessment. Users reviewed simulated suboptimal HN and GYN treatment plans in a clinic-like interface that included axial computed tomography (CT) images with isodose overlays, structure contours, dose-volume histograms (DVH), and selected dose statistics. During training modules, a high-quality reference dose distribution was displayed alongside the simulated plan to support comparison and feedback.

Training included introductory examples, self-guided modules, quizzes, and formal assessments. Introductory examples demonstrated clear plan-quality deficiencies and were static. In self-guided modules, users generated previously unseen suboptimal dose distributions at selectable difficulty levels without advance knowledge of the underlying deficiency.

\begin{figure}[tbp]
  \centering
  \includegraphics[width=\linewidth]{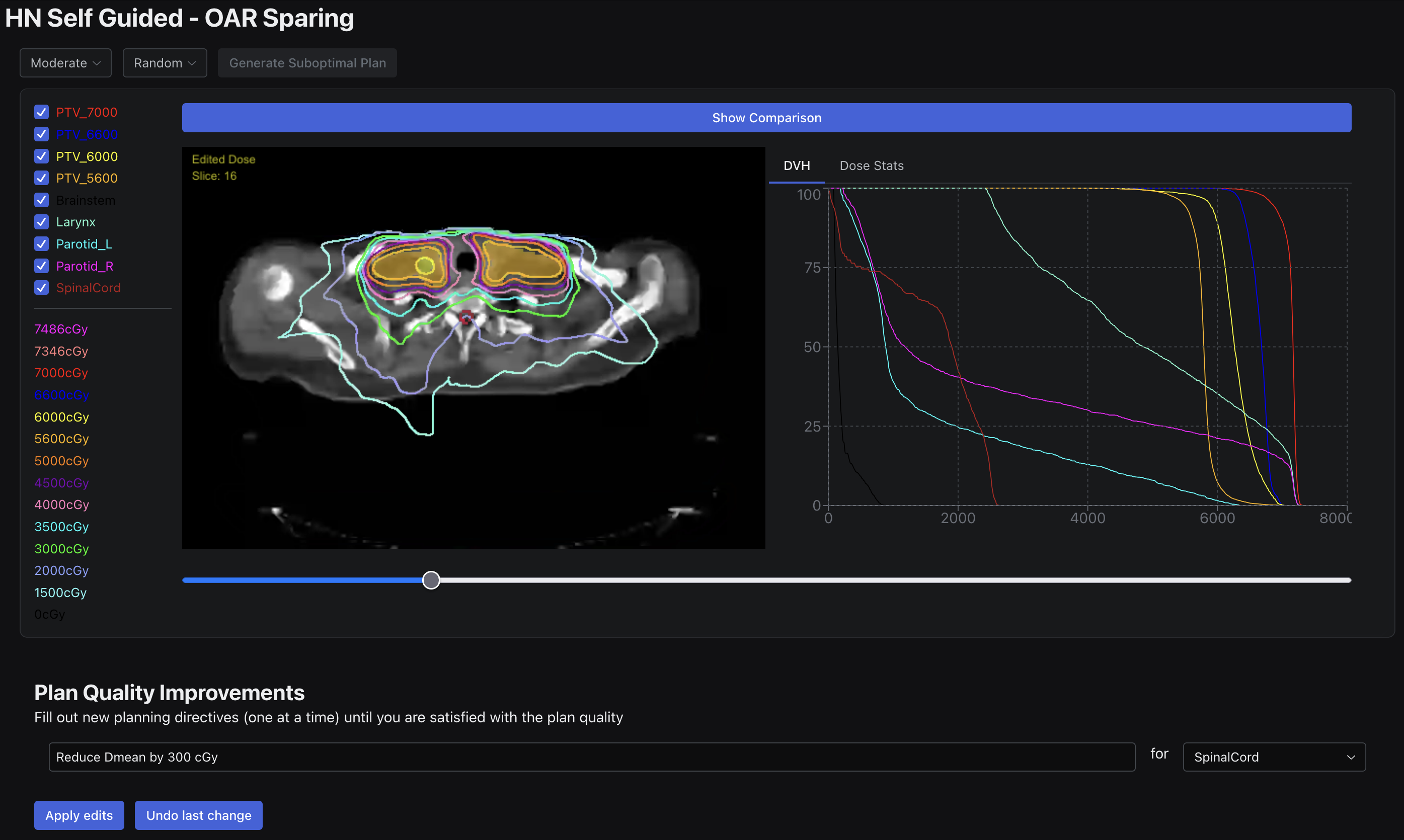}
  \caption{Representative self-guided module for reviewing head and neck plans with poor organ-at-risk sparing. Users can review CT, isodose, contour, dose-volume histogram, and dose-statistics information and enter natural-language planning directives.}
  \label{fig:self_guided_oar}
\end{figure}

\begin{figure}[tbp]
  \centering
  \includegraphics[width=\textwidth]{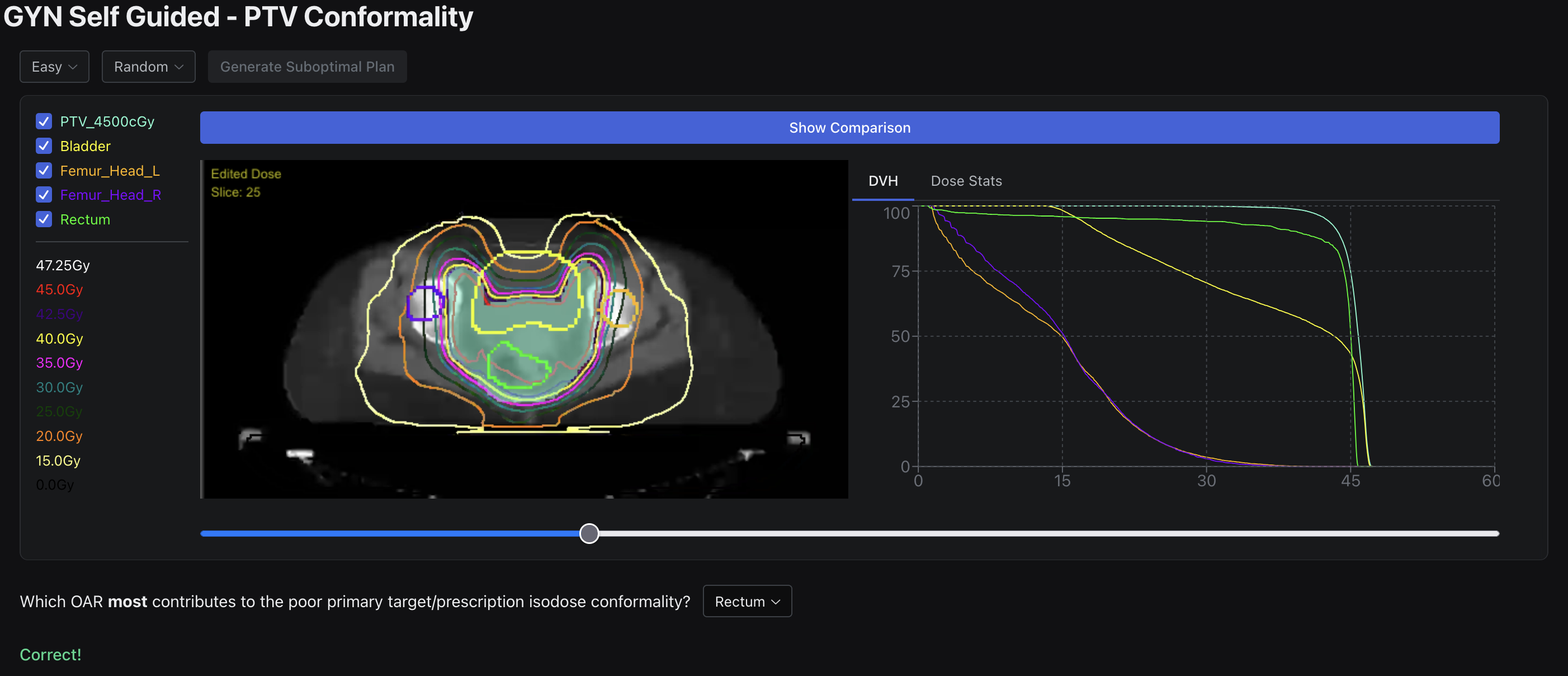}
  \caption{Representative self-guided module for reviewing gynecological plans with poor target coverage. Users identify the organ-at-risk whose excessive sparing contributed to compromised target coverage.}
  \label{fig:self_guided_ptv}
\end{figure}

Two categories of plan-quality deficiency were simulated: poor organ-at-risk (OAR) sparing or poor target coverage caused by excessive OAR sparing. When reviewing OAR sparing, users could enter natural-language planning directives, such as requests to reduce the mean or maximum dose to a specified structure, and the system generated an updated dose distribution for iterative review (\Cref{fig:self_guided_oar}). For target coverage, users identified the OAR for which excessive sparing contributed to inadequate coverage, with immediate system feedback (\Cref{fig:self_guided_ptv}).

\subsection{AI Dose-Modification Model and Reference Cases}
Reference dose distributions were drawn from 11 clinical HN volumetric-modulated arc therapy (VMAT) plans and 20 GYN VMAT-like dose distributions generated using pretrained dose-prediction models~\autocite{gronbergDeepLearningGYN2023}. These represented high-quality plans and served as starting points for simulating suboptimal plans. The HN plans used prescriptions of 60-70Gy and included two to five target volumes, whereas the GYN plans used a 45Gy prescription and a single target volume.

Suboptimal dose distributions were generated using previously developed ``Virtual Dosimetrist'' deep learning models~\autocite{gayInteractiveVirtualDosimetrist2026}. These models modify an existing dose distribution in response to language-based prompts and were used to simulate poor OAR sparing or poor target coverage. All dose modification was performed by the deep learning models without integration into a treatment planning system.

\subsection{Generation of Simulated Suboptimal Plans}
Model inputs included the CT image, initial dose distribution, potential dose mask, planning target volume masks with prescription dose encoded, expanded OAR masks, and a system-generated language prompt describing the requested dose modification. The models used in this study were similar to those previously described~\autocite{gayInteractiveVirtualDosimetrist2026}, with minor changes including a larger learning rate and removal of OAR names from training prompts for generalization across disease sites.

Poor OAR sparing was simulated by prompting the model to increase dose to selected OARs. Eligible structures and dose-change magnitude varied by disease site and difficulty level. Difficulty-specific scaling rules and safeguards were used to avoid clinically-unrealistic changes, including excessive dose increases in structures adjacent to high-dose target volumes. Full details are provided in \supplementary{app:oar_sparing}.

Poor target coverage was simulated by prompting the model to spare a nearby OAR aggressively, thereby compromising coverage of the high-dose target. Candidate OARs were selected using predefined spatial and dosimetric criteria to ensure plausible trade-offs between target coverage and normal-tissue sparing. Examples were visually reviewed during development to confirm that they represented realistic plan-quality deficiencies across difficulty levels. Full details are provided in \supplementary{app:target_coverage}.

During training, users could select a specific structure for focused practice or allow the system to choose a structure randomly. Random selection was encouraged to better approximate clinical plan review, in which the location and type of plan-quality deficiency are not known in advance.

\subsection{Technical Deployment}
The simulator was implemented as a Python-based web application~\autocite{Reflex2025, vanrossumPython3Reference2009}. Natural-language prompt validation used an open-source pipeline~\autocite{honnibalSpaCyIndustrialNatural2020} and deep learning models were replicated across available graphical processing units (GPUs) and handled concurrent prediction requests~\autocite{LitServe2025}. Major system components were containerized to support reproducible deployment, and the study deployment used two GPU servers.

To reduce transfer of sensitive patient data to users’ browsers, CT images, structures, and dose distributions were rendered on the backend and transmitted as compressed images for display. This design allowed access across participating institutions while limiting exposure of underlying patient datasets. Additional implementation details are provided in \supplementary{app:software}.

Technical deployment validation assessed whether the system could support remote, browser-based plan review, dynamic generation of suboptimal dose distributions, natural-language plan-improvement directives, and review of updated dose distributions.

\subsection{Clinician-Rated Realism}
Simulated suboptimal dose distributions were reviewed by experienced clinicians to assess visual realism and agreement with system-assigned difficulty. Because the dose-modification models were trained on HN data, an initial review assessed whether the models could generalize to GYN examples. Minor adjustments, primarily involving input structure definitions, were incorporated before the final study deployment.

Two radiation oncologists independently reviewed 46 HN and 36 GYN simulated examples. Reviewers scored whether each dose distribution appeared realistic and whether the apparent difficulty matched the system-assigned level. Agreement between clinician-rated and system-assigned difficulty was estimated with a 95\% confidence interval (CI).

\subsection{Educational Effectiveness Outcomes}
Quizzes and formal assessments used interfaces similar to the training modules without displaying the high-quality reference dose. Quizzes were available throughout training for self-assessment and generated downloadable feedback reports, whereas formal assessments were administered only at baseline and at study completion.

Assessment questions evaluated whether a plan could be reasonably improved, which region would most benefit from plan improvement, and, for OAR sparing examples, how the user would direct plan improvement. The primary educational outcome was paired change in assessment score from baseline to follow-up. A 10 percentage-point increase in mean score was selected as evidence of educational effectiveness based upon similar values in the literature~\autocite{alfieriDevelopmentImpactEvaluation2012, bruppacherSimulationbasedTrainingImproves2010, dsouzaEvaluatingImpactIntegrated2014, khooProstateContouringVariation2012, phamMultidisciplinaryEvaluationWebbased2016}. Additional assessment details are provided in \supplementary{app:assessment}.

\subsection{End-User Acceptability Outcomes}
Secondary outcomes included self-reported confidence in recognizing and addressing plan-quality deficiencies, measured before and after training on a 1-5 Likert scale~\autocite{likertTechniqueMeasurementAttitudes1932}. Post-training surveys assessed usability, perceived knowledge gain, interest in future use, and likelihood of recommending the simulator to others. Free-text feedback was reviewed to identify requested improvements and implementation barriers.

\subsection{Statistical Analysis}
Assessment-score changes were analyzed using paired comparisons within each cohort. Phase 1 and phase 2 were analyzed separately to avoid combining groups with different access durations and training contexts. After assessment of distribution normality, mean paired score changes were tested using one-sided paired Student’s \textit{t}-test, with the alternative hypothesis that follow-up scores were higher than baseline scores~\autocite{studentProbableErrorMean1908}.

Changes in self-reported confidence were analyzed using one-sided Wilcoxon signed-rank test, with the alternative hypothesis that confidence increased after training~\autocite{Wilcoxon1945}. Agreement between clinician-rated and system-assigned example difficulty was estimated using bootstrap resampling with 2000 resamples to generate 95\% CI. Statistical significance was defined as $p < 0.05$.

\section{Results}

Physician review supported the realism and difficulty levels of the simulated plans. All reviewed examples were judged visually realistic. Agreement between physician ratings and system-assigned difficulty was 85\% (95\% CI 78-93\%), and all examples were rated within one difficulty level of the system-assigned level.

\begin{figure}[tbp]
  \centering
  \includegraphics[width=\linewidth]{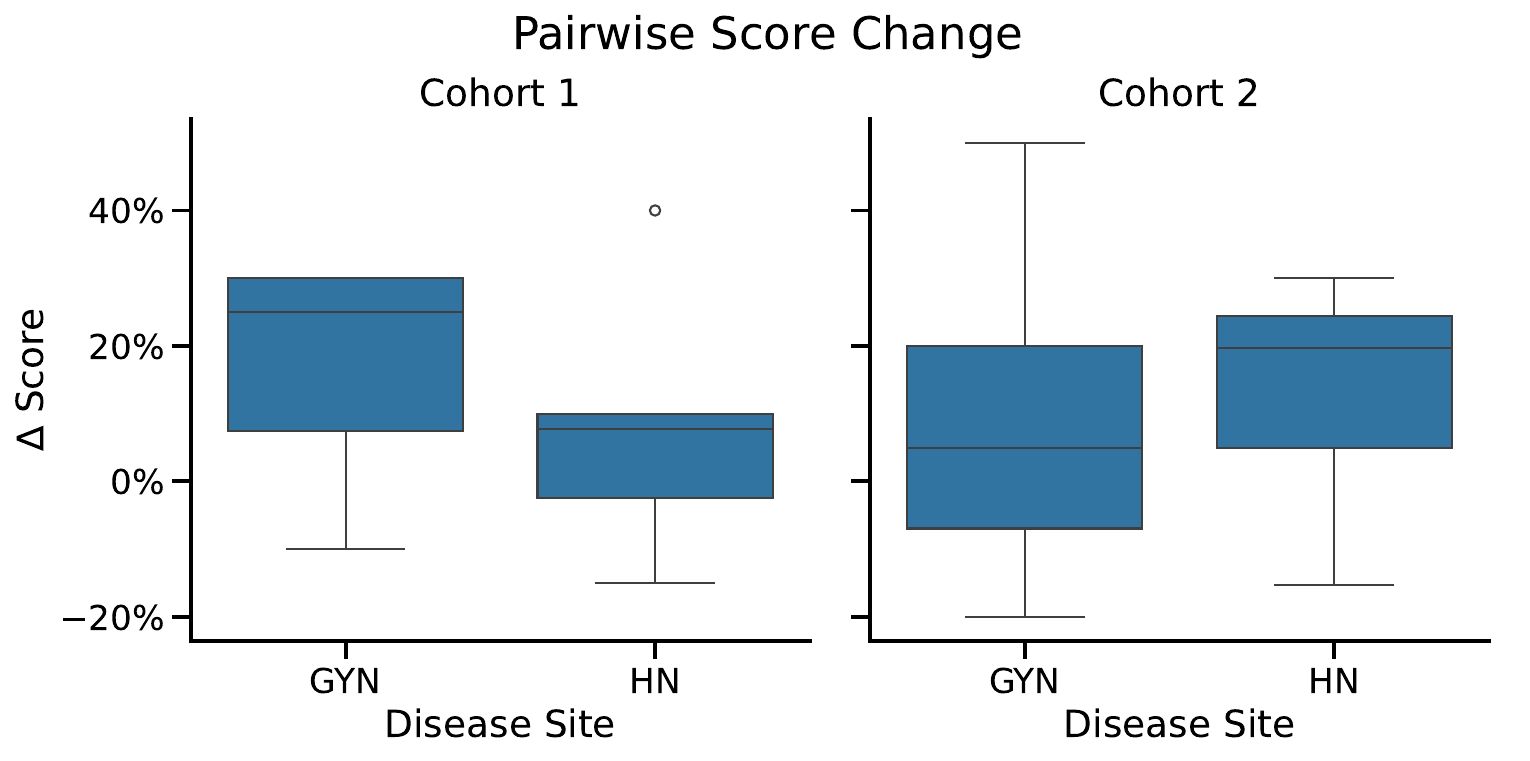}
  \caption{Paired change in plan-review assessment score after simulator use, relative to baseline.}
  \label{fig:pairwise}
\end{figure}

Assessment scores improved after simulator use across most cohorts and disease sites (\Cref{fig:pairwise}, \Cref{tab:scores}). In cohort one, the mean pairwise score increase was 11.9 percentage points overall (95\% CI 3.0-20.8; p=0.006); with site-specific increases of 17.5 percentage points for GYN and 6.3 percentage points for HN. In cohort two, the mean pairwise score increase was 11.3 percentage points overall (95\% CI 1.5-21.2; p=0.014); with site-specific increases of 9.5 percentage points for GYN and 13.3 percentage points for HN.

\begin{table}[ht]
  \centering
  \begin{tabular}{lcccc}
    \toprule
    & \multicolumn{2}{c}{GYN} & \multicolumn{2}{c}{HN} \\
    \cmidrule(lr){2-3} \cmidrule(lr){4-5}
    & Start & End & Start & End \\
    \midrule
    Physicist & 50.0 (11.5) & 70.0 (16.3) & 45.0 (17.3) & 60.0 (14.1) \\
    RO Resident & 36.0 (17.4) & 45.5 (7.6) & 45.1 (17.6) & 58.4 (13.7) \\
    Therapist & 45.0 (12.9) & 60.0 (14.1) & 52.4 (15.6) & 50.0 (8.2) \\
    \bottomrule
  \end{tabular}
  \caption{Mean participant assessment scores (standard deviation). Note that physicists and therapists had access to the training tool for approximately 1 week, while RO residents had access for approximately 4 weeks. All values are in percentages. RO: radiation oncology.}\label{tab:scores}
\end{table}

Performance gains differed by question type. In cohort one, accuracy in distinguishing high-quality from suboptimal plans increased by 27.5 percentage points for GYN and 6.7 percentage points for HN, and accuracy in identifying the specific region most needing dose quality improvement increased by 7.5 percentage points for GYN and 3.2 percentage points for HN. In cohort two, discrimination between high-quality and suboptimal dose distributions changed little (1.0 point) for GYN and decreased modestly (2.3 points) for HN, but identification of the region most needing dose improvement increased by 14.7 percentage points for GYN and 29.9 percentage points for HN.

\begin{figure}[tbp]
  \centering
  \includegraphics[width=\linewidth]{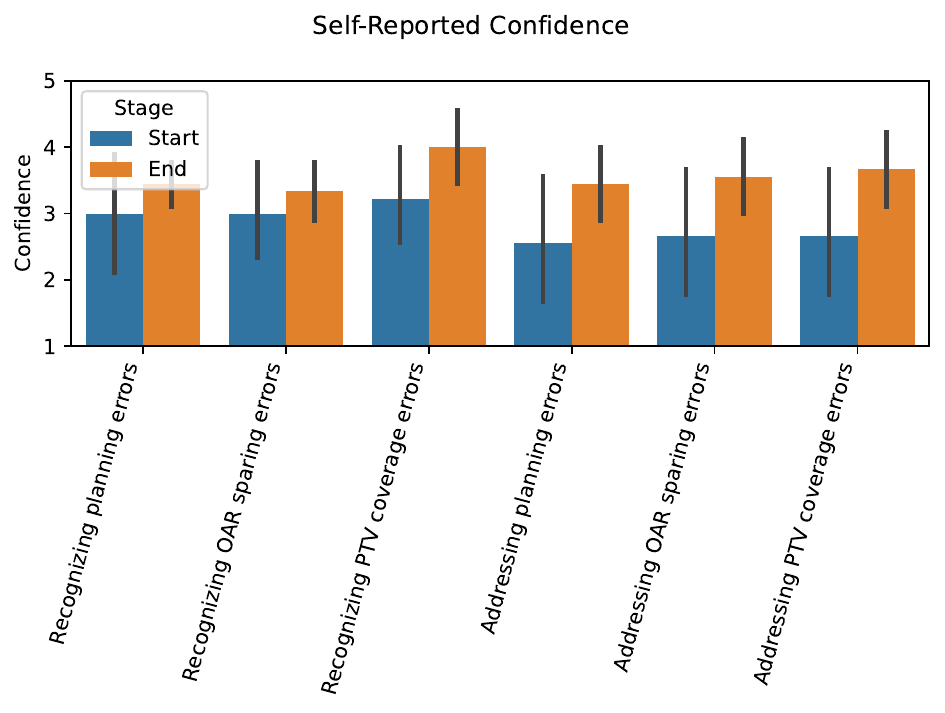}
  \caption{Self-reported confidence before and after simulator use. Responses were measured on a 1-5 scale, with higher scores indicating greater confidence. Error bars indicate 95\% confidence interval.}
  \label{fig:confidence}
\end{figure}

Participant confidence increased after training across all survey items, both in recognizing plan quality issues and addressing them effectively (\Cref{fig:confidence}). These increases were statistically significant for questions related to addressing planning errors (p < 10\textsuperscript{-6}). CIs also narrowed following training, indicating reduced variability in perceived confidence among participants.

User feedback supported the educational value of the simulator. Participants rated the platform favorably for ease of use, usefulness of preliminary training, helpfulness of high-quality plan comparisons, increased knowledge of how plans can be realistically updated, interest in future use, and willingness to recommend the tool. Suggested improvements included sagittal and coronal views, isodose toggling, access to planning goals or guidelines, and support for more complex or multi-structure directives. Specific feedback scores are provided in \supplementary{app:feedback}.

Retention differed substantially between cohorts. Sixteen local participants completed the approximately 1-week study, whereas 10 of 61 enrolled international participants completed at least 4 weeks of use and follow-up evaluation. Partial engagement was more common, but sustained longitudinal participation was limited, particularly where network performance, remote access, and competing clinical responsibilities affected use outside protected training time.

\section{Discussion}
In this study, we developed and evaluated an AI-based simulator for radiotherapy plan quality review across multiple training environments. The simulator improved users' ability to evaluate treatment plans and increased confidence in recognizing and addressing suboptimal plan quality. These findings were observed in both a local one-week cohort and an international multicenter cohort with several weeks of access, suggesting that the educational value of this approach is robust across differences in clinical background, experience level, and training environment.

A central strength of the simulator is its alignment with established principles of adult learning. The platform allowed users to choose when to practice, which difficulty levels to review, and how deeply to engage with the AI to improve simulated plan quality. Such learner autonomy is associated with improved motivation and learning outcomes in adult education~\autocite{minhasEffectsPassiveActive2012, montemayorAAPMWGTEACHReport2025}. In clinical training, these opportunities are constrained by case availability, scheduling, competing clinical priorities, and patient safety. By contrast, the simulator provides diverse cases and effectively unlimited practice opportunities, both of which are important for developing expertise~\autocite{ericssonRoleDeliberatePractice1993}. Because users can practice without risk to patients, the platform provides a low-stakes environment for deliberate practice in a high-risk clinical domain~\autocite{barryissenbergFeaturesUsesHighfidelity2005, mcgaghieDoesSimulationBasedMedical2011, richardsEffectivenessHighStakesTesting2020}.

The simulator also provides rapid feedback, a major challenge of clinical education. In routine practice, trainees may wait hours or days between requesting a plan modification and seeing the resulting dose distribution. Such delays can disrupt the cognitive context in which the original evaluation was performed. In this platform, user-directed dose modifications were generated in seconds to minutes; in practice, dose inference was rarely limiting, with network bandwidth often becoming the main constraint. This rapid feedback is a defining feature of effective simulation-based education and is essential for deliberate practice~\autocite{ericssonDeliberatePracticeAcquisition2004, ericssonDeliberatePracticeAcquisition2008, ericssonRoleDeliberatePractice1993, barryissenbergFeaturesUsesHighfidelity2005, kehrerDoesImmediateFeedback2013, luImmediateDelayedFeedback2021, taxipulatiInfluenceFeedbackContent2021}.

In this study, suboptimal examples were generated as departures from high-quality reference plans, including both obvious deficiencies and more subtle cases. This design was intentional because even clinically-accepted plans are not necessarily as high-quality as reasonably achievable~\autocite{mooreQuantifyingUnnecessaryNormal2015b}. Including both grossly unacceptable plans and plans closer to clinical acceptability broadened the educational relevance of the simulator and helped avoid training users to assume that meeting minimum planning goals is equivalent to achieving high-quality planning.

Participants reported increased confidence in both recognizing when plans could be improved and addressing deficiencies. Before training, participants reported lower confidence (mean score $\leq$3 on a 1-5 scale) for most plan-review skills, whereas post-training the mean score exceeded 3 for all survey items. This increase further indicates the educational value of the simulator, although the subjective nature of confidence scores should be interpreted alongside the quantitative assessment performance.

Across both cohorts, participants demonstrated meaningful improvements in plan assessment performance, although the magnitude of improvement differed by disease site. GYN plan review scores improved across disciplines, particularly in the one-week cohort. By contrast, HN improvements were more modest after one week, although physicists maintained strong performance. In the longer-duration cohort of radiation oncology residents, improvement in HN plan review exceeded that observed for GYN plans. These differences likely reflect differences in plan complexity. GYN cases in this study included fewer structures, whereas HN plans included multiple targets, numerous organs at risk, and more complex dose distributions. GYN review skills may therefore improve rapidly but reach a ceiling, whereas meaningful improvement in HN review might require sustained simulator use.

Participant background also contributed to outcome differences. Physicists and radiation oncology residents improved across both disease sites, whereas therapist scores increased for GYN training but decreased for HN. Because physicists and radiation oncologists typically have more direct clinical responsibility for plan review, they may have entered training with baseline conceptual frameworks that the simulator could reinforce. Users with less prior plan review exposure may require longer training, especially for more complex disease sites.

Cohort two scores were lower than cohort one for distinguishing high-quality plans from suboptimal plans. Further analysis suggested that this difference was driven primarily by cohort two identifying high-quality plans as still requiring improvement, whereas both cohorts improved similarly in identifying suboptimal plans. Because the training modules exclusively presented suboptimal dose distributions, this finding is unsurprising and likely reflects greater exposure to deficient examples during the longer training period. Future versions should include high-quality plans for direct review, so users learn not only to identify suboptimal plans, but also to recognize when a plan is already as high quality as reasonably achievable.

Cohort two also had substantial attrition, with only 10 of 61 participants completing at least four weeks of use. Several factors likely contributed. Network performance varied across sites and, in some settings, caused latency or unresponsive interface behavior. Because the educational experience depended on rapid iteration, even moderate delays reduced engagement. The longer study period also required sustained voluntary participation that was not formally embedded in protected educational time. In addition, cohort one participants had more direct contact with the study team, which supported continued engagement.

Several limitations should be considered. First, plan quality assessment is inherently subjective. Some high-quality reference plans might still have been reasonably improvable in specific clinical contexts, so participants with advanced review skills may have been marked incorrect. Similarly, when a suboptimal dose distribution was generated by modifying dose to one structure, the resulting plan-quality deficit could affect multiple structures. Future assessments should consider accepting multiple clinically-reasonable answers, for example by comparing reference and suboptimal dose distributions and defining acceptable responses according to prespecified dose-change thresholds.

Second, the attrition rate was high for the international cohort. This was largely due to the impacts of poor network performance and data transfer speeds. Future work should evaluate distributed deployment or alternative data-delivery strategies to improve performance across geographically dispersed sites.

Future development could support more complex planning directives, including simultaneous optimization of multiple structures and explicit target-coverage correction. Participants also requested additional visualization tools, particularly isodose toggling and sagittal or coronal views. Case-specific planning goals could be incorporated in future versions, although they should be designed carefully to support conceptual plan-quality assessment rather than checklist-based review.

To our knowledge, this is the first AI-based simulation environment designed specifically for radiotherapy plan review. Prior educational tools have improved access to clinic-like cases, anatomy review, contours, treatment plans, or pre-generated simulated errors~\autocite{alfieriDevelopmentImpactEvaluation2012, EContour2026, johnsonAAPMWGPEReport2024, winterInnovativeLearningTool2020}. These approaches provide valuable exposure beyond local caseloads, but the examples are generally static. In contrast, our simulator dynamically generates suboptimal plans and allows users to improve them through natural-language directives, observing the dose consequences of their decisions rather than comparing their response with a fixed answer. This capability moves simulated plan review closer to the interactive, iterative nature of clinical practice.

\section{Conclusions}
This study demonstrates the feasibility and educational value of AI-driven simulation for radiotherapy plan-quality review. By combining dynamic case generation, natural-language plan-improvement directives, rapid feedback, and web-based access, the simulator addresses key limitations of apprenticeship-based training. These findings support interactive AI simulation as a scalable digital-health approach for deliberate practice in radiotherapy education.

\section*{Acknowledgments}
The authors acknowledge the support of the High Performance Computing
for Research facility at The University of Texas MD Anderson Cancer
Center (supported by the NIH/NCI under award number P30CA016672) and
the Texas Advanced Computing Center team for providing computational
resources that have contributed to the results reported in this manuscript.

\section*{Funding Declaration}
H.B. received a UCL ARCHERY research study grant. S.G. received support from the Cancer Answers Scholarship, the Larry
Deaven Ph.D. Fellowship in Biomedical Sciences, and the Dr. John J.
Kopchick Fellowship.

\section*{Author Contribution Statement}
\begingroup
\setlength{\parindent}{0pt}
S.G. contributed to conceptualization, data curation, formal analysis, funding acquisition, investigation, methodology, resources, software, validation, visualization, writing - original draft, and writing - review and editing.

T.N. contributed to conceptualization, data curation, formal analysis, investigation, methodology, resources, and writing - review and editing.

A.G. contributed to investigation, methodology, resources, and writing - review and editing.

J.L. contributed to investigation, resources, and writing - review and editing.

K.B. contributed to investigation, methodology, resources, and writing - review and editing.

J.P. contributed to investigation, methodology, resources, and writing - review and editing.

H.B. contributed to investigation, methodology, resources, and writing - review and editing.

C.T. contributed to investigation, methodology, resources, and writing - review and editing.

N.J. contributed to investigation, methodology, resources, and writing - review and editing.

Z.Y. contributed to validation and visualization.

A. J. contributed to validation and visualization.

B.B. contributed to resources, validation, and visualization.

B.P. contributed to conceptualization, formal analysis, investigation, methodology, resources, and writing - review and editing.

C.P. contributed to conceptualization, formal analysis, investigation, methodology, resources, and writing - review and editing.

S.S. contributed to conceptualization, formal analysis, investigation, methodology, resources, and writing - review and editing.

C.C. contributed to conceptualization, formal analysis, investigation, methodology, resources, and writing - review and editing.

L.C. contributed to conceptualization, formal analysis, funding acquisition, investigation, methodology, project administration, resources, supervision, validation, and writing - review and editing.

\ifarxiv
\section*{Planning Quality Consortium}\label{sec:consortium}
\addcontentsline{toc}{section}{Planning Quality Consortium}
Salsabil Abdelrahman,
Dini Alyani,
Jade Bonfils-Persson,
Aldho Bramantyo,
Arturo Calvo,
Diana Carrasco,
Darlingtone Chikwanha,
Chandler Collins,
Vitaliy Davidov,
Parmeswaran Diagaradjane,
Sapna Diayar,
Katlego Didimalang,
Jingwei Duan,
Diynie Fadhilla Fahmi,
Ziyu Fu,
Derek Garcia,
Ryan Garland,
Madison Grayson,
Fada Guan,
Ali Haider,
Serestine Haitembu,
Richard Halley-Stott,
Ashley Harrington,
Soleil Hernandez,
Kristen Humphries,
Jimmy Huynh,
Ashwath Kapilavai,
Vindu Kathriarachchi,
Reni Yuditha Katherine,
Jonathan Kittle,
Danae Koetaan,
Jaesang Lee,
Alexandra Leone,
Freddy Linardo,
Shanice Litchmore,
Duncan Llope,
Laura Lock,
Dennis Mackin,
Taylor Meyers,
David Miti,
Faatimah Mohammed,
Portia Monyake,
Lulu Ndabula,
Grace Nehring,
Lindah Ntabi,
Kyuhak Oh,
Thalia P. Oktariana,
Alireza Omidi,
Jasmine Orlam,
Yusuf Parker,
Prissen Perumal,
Tony Phillips,
Aditya Prakoso,
Aulia Rahardjo,
Thato Ramolefhe,
Travis Rougeau,
Vivi Permata Sari,
Sandor Schokker,
Luke Schutz,
Mofolane Sello,
Bangu Shabane,
Marliana Sihombing,
Hannah Simonds,
Pearse Sylvester,
Rahma Tahir,
Grace Ungchusri,
Marcia Venter,
Natalie West,
Giselle Wheeler,
Nicolette Williams,
Elrike Wolmarans,
Chandler Wood,
Jinzhong Yang,
Michael Yang,
Sanggitha Yuningtyas.
\fi

\endgroup

\printbibliography[heading=bibintoc]

\ifarxiv\else
\processdelayedfloats
\fi

\ifarxiv
\clearpage
\appendix
\section*{Appendix}
\addcontentsline{toc}{section}{Appendix}
\setcounter{subsection}{0}
\setcounter{figure}{0}
\setcounter{table}{0}
\setcounter{equation}{0}
\renewcommand{\thesubsection}{A\arabic{subsection}}
\renewcommand{\thefigure}{A\arabic{figure}}
\renewcommand{\thetable}{A\arabic{table}}
\renewcommand{\theequation}{A\arabic{equation}}
\renewcommand{\theHsubsection}{A\arabic{subsection}}
\renewcommand{\theHfigure}{A\arabic{figure}}
\renewcommand{\theHtable}{A\arabic{table}}
\renewcommand{\theHequation}{A\arabic{equation}}
\let\section\subsection
\crefalias{subsection}{appendix}

\section{Software Implementation and Deployment Architecture}
\label{app:software}
The training website frontend and backend were implemented in Python version 3.10 using the Reflex framework~\autocite{Reflex2025} version 0.8.17, which compiles Python components to JavaScript for frontend execution. Minimal custom JavaScript was used and was reserved primarily for performance-critical tasks. Natural language prompt parsing used the pretrained English ``en\_core\_web\_sm''  spaCy pipeline~\autocite{honnibalSpaCyIndustrialNatural2020} version 3.8.0 for pre-processing inputs and identifying if prompts did not contain all information needed for a valid planning directive. All deep learning inference was served using LitServe~\autocite{LitServe2025} version 0.2.16 to replicate models across available GPUs, handle prediction requests, and return inference results concurrently.

Deployment was designed to require relatively modest hardware resources while remaining reproducible. Major system components were containerized using Docker. For the study deployment, two GPU servers hosted the deep learning models: one server with four Nvidia V100 GPUs with 16GB memory each and one server with two Nvidia RTX 5000 GPUs with 32GB memory each, both running CUDA 12. A schematic representation of the deployment design is shown in \Cref{fig:deployment}.

\begin{figure}[h]
  \centering
  \includegraphics[width=1\linewidth]{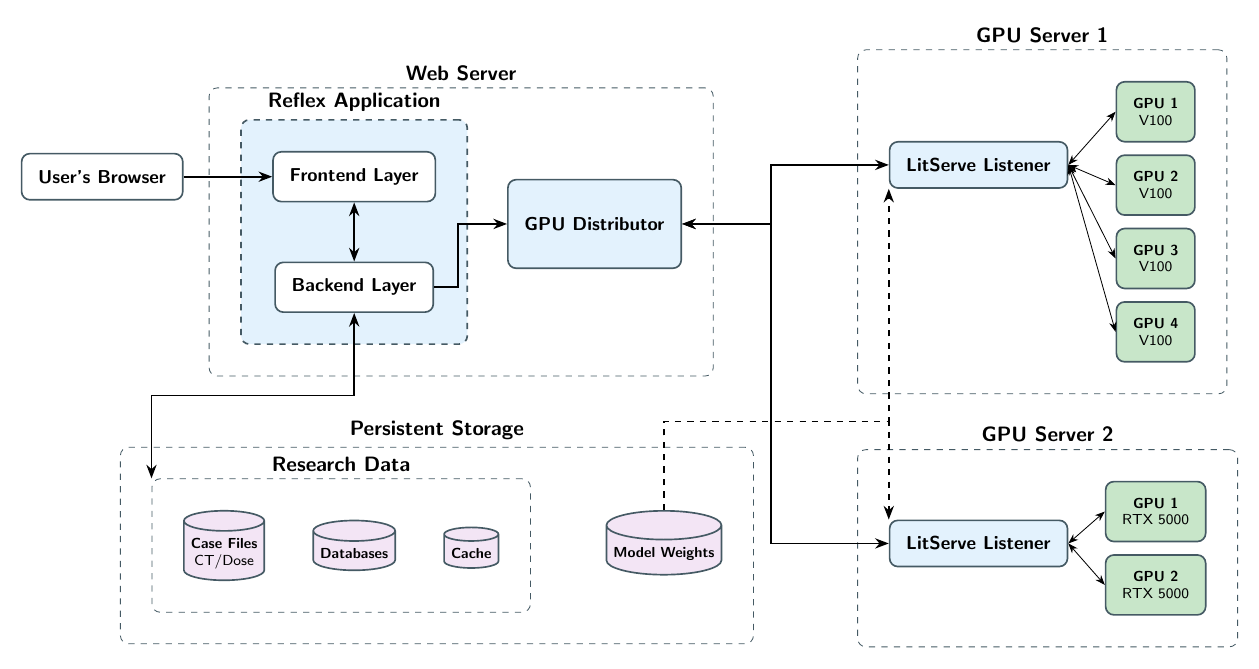}
  \caption{Simplified schematic of deployment architecture. The Reflex framework allowed writing the frontend and the backend as a single project in Python. A robust network distributor could send and receive predictions from arbitrary available GPU-equipped servers (two in this work), which themselves could host arbitrary numbers of GPUs. This flexibility, combined with the containerization of all major components (in blue boxes), allows for rapid, scalable, and robust deployment across varying hardware.}
  \label{fig:deployment}
\end{figure}

\section{Reference Cases and Model Inputs}
The simulator used high-quality reference dose distributions as starting points for generating suboptimal examples. Eleven HN clinical VMAT plans were curated from routine clinical practice at a comprehensive cancer center. These plans had primary prescriptions ranging from 60Gy to 70Gy, most commonly 70Gy, and included two to five target volumes, most commonly three.

The GYN dataset consisted of 20 VMAT-like dose distributions generated using previously developed dose-prediction models shown to produce high-quality dose distributions~\autocite{gronbergDeepLearningGYN2023}.
All GYN examples used a 45Gy prescription and a single target volume. These HN and GYN reference distributions were treated as high-quality achievable plans and were used as the initial dose distributions from which the dose-modification models generated simulated suboptimal examples.

Virtual Dosimetrist models~\autocite{gayInteractiveVirtualDosimetrist2026} modified existing dose distributions in response to language-based prompts. Model inputs consisted of a normalized CT image, the initial dose distribution, a potential dose mask, planning target volume masks with prescription dose encoded voxelwise in centigray, organ-at-risk masks isotropically expanded by 1.5cm, and a language prompt describing the requested dose modification. Relative to the previously described models, the models used here were trained with a larger initial learning rate of $8.5 \times 10^{-4}$ during training and omitted OAR names from the training prompts to promote generalization across treatment sites.

\section{Generation of Poor OAR Sparing Examples}
\label{app:oar_sparing}

Poor organ-at-risk sparing was simulated by selecting an eligible organ at risk and prompting the AI model to increase dose to that structure. In the HN dataset, eligible organs at risk included the brainstem, esophagus, larynx, left parotid, right parotid, and spinal cord. In the GYN dataset, eligible organs at risk included the bladder, rectum, and femoral heads.

Eligibility depended on the selected difficulty level because easier examples were designed to permit larger and more visually apparent dose increases. For easy examples, eligible organs at risk required a mean dose of at least 33\% of the primary prescription. For moderate examples, eligible organs at risk required a mean dose of at least 20\% of the primary prescription. For difficult examples, all listed organs at risk were eligible.

During training, users could select a specific organ at risk for focused practice or allow the system to choose one randomly. Random selection was encouraged because it better simulated clinical plan review, in which the reviewer is not told in advance which structure is affected. After OAR selection, the model was prompted to increase dose to the selected structure using difficulty- and disease-site-specific scaling rules.

\begin{table}[h]
  \centering
  \begin{tabular}{lll}
    \toprule
    Difficulty & HN s\textsubscript{raw} Scaling Range & GYN s\textsubscript{raw} Scaling Range \\
    \midrule
    Easy & 0.25 - 0.40 &  0.20 - 0.35 \\
    Moderate & 0.15 - 0.25 &  0.10 - 0.20 \\
    Difficult&  0.10 - 0.15 &  0.05 - 0.10 \\
    \bottomrule
  \end{tabular}
  \caption{Raw scaling values for simulating poor organ at risk sparing. s\textsubscript{raw}: the raw scaling value.}
  \label{tab:raw_scale_oar}
\end{table}

A raw scaling value, s\textsubscript{raw}, was randomly drawn from the appropriate uniform distribution with upper and lower bounds defined in \Cref{tab:raw_scale_oar}. A falloff-correction factor was then computed to reduce the magnitude of dose increases for structures with rapid dose falloff, which are often located in low-dose regions or immediately adjacent to high-dose target volumes. The falloff-corrected scaling factor s was defined in \Cref{eq:falloff_cor}.

\begin{equation}
  \label{eq:falloff_cor}
  s = \left( 1 - \frac{D_{\textrm{min, OAR}}}{D_{\textrm{max, OAR}}} \right) \cdot s_{raw}
\end{equation}

Additional safeguards were applied for OARs near the primary target to
avoid visually or clinically unrealistic dose increases. If
D\textsubscript{75,OAR} was within 500cGy of the primary prescription
dose, the scaling factor was reduced as described in \Cref{eq:scaling_cor1}.

\begin{equation}
  \label{eq:scaling_cor1}
  s = \ \left\{
    \begin{array}{l}
      0.2 \cdot s, \textrm{ if Easy} \\
      0.1 \cdot s, \textrm{ if Moderate} \\
      0.05 \cdot s, \textrm{ if Difficult}
    \end{array} \right.\
  \end{equation}

  If that condition was not met but D\textsubscript{50,OAR} was within
  500cGy of the prescription dose, the scaling factor was reduced as
  described in \Cref{eq:scaling_cor2}
  \begin{equation}
    \label{eq:scaling_cor2}
    s = \ \left\{
      \begin{array}{l}
        0.4 \cdot s, \textrm{ if Easy} \\
        0.3 \cdot s, \textrm{ if Moderate} \\
        0.2 \cdot s, \textrm{ if Difficult}
      \end{array} \right.\
    \end{equation}

    Otherwise, the falloff-corrected scaling factor was left unchanged. All scaling values and corrections were derived through empirical exploration and careful visual inspection to ensure that dose distributions appeared visually realistic and reflected appropriate difficulty levels, with input from experienced clinical staff.

    Finally, the absolute dose increase applied to the OAR was calculated as a function of the existing mean dose. A minimum increase of 150cGy was enforced to avoid clinically insignificant perturbations (\Cref{eq:min_increase}).
    \begin{equation}
      \label{eq:min_increase}
      change = \max{(150\textrm{cGy}, s \cdot D_{\textrm{mean,OAR}})}
    \end{equation}

    The final language prompt sent to the dose-modification model was ``Increase the mean dose by \textit{change} cGy'', where change was the absolute dose increase calculated above. The model then modified the high-quality reference dose distribution within implicitly learned bounds of clinical realism.

    \section{Generation of Poor Target-Coverage Examples}
    \label{app:target_coverage}
    Poor target coverage was simulated indirectly. The target was not selected by the system as the structure to which the AI directly applied dose modification. Instead, a nearby OAR was aggressively spared, inducing compromised coverage of the high-dose target in a clinically plausible trade-off between target coverage and normal-tissue sparing.

    Candidate organs at risk were selected using spatial and dosimetric criteria. The spinal cord was excluded because of its long lateral extent. Candidate organs at risk were required to overlap the primary target along the superior–inferior axis, be within 2.5cm of the target in the axial plane, and have a mean dose meeting the relevant disease-site and difficulty-specific threshold.

    For easy HN examples, the OAR mean dose was required to be at least 40\% of the primary prescription. For all other HN difficulty levels and for all GYN examples, the organ-at-risk mean dose was required to be at least 25\% of prescription. In rare cases in which no organ at risk satisfied these criteria, the structure closest to the primary target was selected automatically.

    \begin{table}[h]
      \centering
      \begin{tabular}{lll}
        \toprule
        Difficulty & HN Scaling Range & GYN Scaling Range \\
        \midrule
        Easy & 0.30 - 0.60 &  0.20 - 0.35 \\
        Moderate & 0.15 - 0.30 &  0.10 - 0.20 \\
        Difficult&  0.10 - 0.15 &  0.05 - 0.10 \\
        \bottomrule
      \end{tabular}
      \caption{Raw scaling values for simulating poor target coverage.}
      \label{tab:raw_scale_ptv}
    \end{table}

    After the contributing organ at risk was selected, a scaling value, s, was drawn from the uniform distribution corresponding to disease site and difficulty level (\Cref{tab:raw_scale_ptv}). Falloff correction was not applied for target-coverage simulations. The organ-at-risk dose metric used in the reduction prompt depended on disease site, difficulty level, and selected structure.
    \begin{itemize}
      \item For HN cases, the initial metric was D\textsubscript{min,OAR}
      \item For GYN Easy examples, the initial metric was  D\textsubscript{max,OAR}
      \item Otherwise, for GYN examples in which the femoral heads were selected, the metric was D\textsubscript{mean,OAR}
      \item Finally, for all other GYN examples, the metric was D\textsubscript{min,OAR}
    \end{itemize}

    As before, these empirical rules were selected through visual inspection and clinical review to produce realistic dose distributions across disease sites and difficulty levels. The requested dose reduction was calculated as a function of the selected organ-at-risk metric. A minimum decrease relative to prescription dose was enforced to avoid clinically insignificant changes (\Cref{eq:min_decrease}).
    \begin{equation}
      \label{eq:min_decrease}
      change = \min{(-0.0067 \cdot\textrm{prescription}, -s \cdot \textrm{metric}_{OAR})}
    \end{equation}

    The model was applied twice to produce more realistic target-coverage degradation. For HN easy and moderate examples, the first prompt targeted minimum dose reduction and the second targeted maximum dose reduction, an approach that more frequently introduced realistic target coverage failures and hotspots. For HN difficult examples and GYN examples, the same metric-based reduction prompt was preserved for both iterations (\Cref{tab:ptv_prompts}).

    \begin{table}[h]
      \centering
      \begin{tabularx}{\textwidth}{lXX}
        \toprule
        Disease Site and Difficulty&  Decrease Prompt 1& Decrease Prompt 2\\
        \midrule
        \makecell[tl]{GYN, all difficulty levels   \\  or \\ HN, ``Difficult''}
        &  Decrease the \textit{metric} dose by
        \textit{change} cGy& Decrease the
        \textit{metric} dose by \textit{change} cGy\\
        \addlinespace
        \midrule
        HN, ``Easy'' or ``Moderate''&  Decrease the minimum dose by
        \textit{change} cGy& Decrease the maximum dose by \textit{change}
        cGy\\
        \bottomrule
      \end{tabularx}
      \caption{Varying prompts used to decrease target coverage. For HN examples with easy or moderate difficulty, the first prompt always requested change in minimum dose and the second requested change in maximum dose. For all other cases, the metric varied based upon pre-defined rules described above, but was the same for both the first and second prompt.}
      \label{tab:ptv_prompts}
    \end{table}

    \section{Natural-Language Directive Processing}
    For OAR sparing modules, users entered planning directives as if communicating with a treatment planner. The system accepted multiple phrasings for similar intent, including verbs such as ``drop'' or ``reduce'' and metric synonyms such as ``Dmean'' or ``mean dose''. Each prompt was analyzed in real time by the spaCy natural-language processing pipeline~\autocite{honnibalSpaCyIndustrialNatural2020} to determine if it contained meaningful dosimetric content and could be interpreted by the dose-modification model.

    If the prompt could not be interpreted, the user was immediately notified that revisions were required, and, when possible, hints provided for which corrections were needed. If the prompt was accepted, it was passed to the AI dose-modification model, which generated an updated dose distribution. Users could then review the modified dose distribution and iteratively submit additional directives until they were satisfied with the simulated plan quality.

    Target-coverage modules did not accept user-supplied prompts. Instead, users selected the OAR whose excessive sparing caused the target-coverage deficiency. This design was chosen because asking users to prescribe a precise increase in OAR dose to correct target coverage would be clinically unrealistic.

    \section{Quiz and Formal Assessment Structure}
    \label{app:assessment}

    Quizzes and formal assessments used interfaces similar to the training modules but omitted high-quality reference dose and dose-difference views. Quizzes were available at-will throughout training and were intended for formative self-assessment. Formal assessments, or exams, were available only at predefined study points through single-use access codes and were used for baseline and follow-up evaluation.

    Quizzes consisted of 10 questions per disease site, whereas formal assessments included 13 questions per site. Each assessment included three categories of questions: determining whether a plan could reasonably be improved, identifying the structure that would most benefit from plan-quality improvement, and entering a planning directive for OAR sparing examples (\Cref{tab:questions}). A predefined mix of difficulty levels was used to mitigate ceiling effects~\autocite{alfieriDevelopmentImpactEvaluation2012}: 30\% easy, 50\% moderate, and 20\% difficult.

    Because quizzes were intended for self-assessment, a PDF report was generated to facilitate review and identify potential areas for improvement. Such feedback reports were not provided for formal assessments.

    \begin{table}[ht]
      \centering
      \begin{tabularx}{\textwidth}{lXX}
        \toprule
        \textbf{Questions} & \textbf{Error Type} & \textbf{Description}\\
        \midrule
        \makecell[tl]{1--4 (Quiz) \\ 1--5 (Exam)} & Mix of high-quality
        and suboptimal, including OAR and target errors  & Yes/No response to ``Can this
        plan be reasonably improved?''\\
        \addlinespace
        \makecell[tl]{5--8 (Quiz) \\ 6--10 (Exam)} & Suboptimal examples, including OAR and target errors & User selects the structure, OAR or target, that would
        most benefit from plan quality improvement. \\
        \addlinespace
        \makecell[tl]{9--10 (Quiz) \\ 11--13 (Exam)} & Suboptimal OAR sparing examples
        & User practices entering a directive to improve plan quality. These items did not contribute to the overall score.\\
        \bottomrule
      \end{tabularx}
      \caption{Quiz and exam question categories and length.}
      \label{tab:questions}
    \end{table}

    \section{Participant Feedback for Platform Usability and Educational Value}
    \label{app:feedback}
    Study participants favorably rated the simulator for ease of use, presentation of information, and future interest (\Cref{tab:survey}). On a 1--5 scaling system, with 1 corresponding to least favorability or agreement and 5 corresponding to greatest, the average rating was over 4 for most items and over 3 for all.

    \begin{table}[ht]
      \centering
      \begin{tabular}{lr}
        \toprule
        Survey Item & Mean Score ($\sigma$) \\
        \midrule
        Ease of use & 3.9 (1.0) \\
        Interface provided the information needed & 3.7 (0.9) \\
        Preliminary training was helpful & 4.4 (1.0) \\
        Display of high-quality plans was helpful & 4.3 (1.1) \\
        Increased my knowledge of how plans can be realistically updated
        & 4.2 (1.0) \\
        Assessments covered same information as training & 4.2 (0.8) \\
        Increased my confidence in recognizing errors & 4.0 (0.7) \\
        Increased my confidence in addressing and fixing errors & 3.9 (0.7) \\
        Would like to use in the future & 4.2 (1.0) \\
        Would recommend & 4.3 (0.9) \\
        \bottomrule
      \end{tabular}
      \caption{Participant rating of simulator usability and perceived educational value. Responses were measured on a 1--5 scale, with 1 indicating strongest disagreement and 5 indicating strongest agreement.
      $\sigma$: standard deviation.}
      \label{tab:survey}
    \end{table}

\fi

\end{document}